\documentclass[prapplied,twocolumn,superscriptaddress,nofootinbib,floatfix]{revtex4-2}
\usepackage{graphicx}
\usepackage{amsmath,amssymb}
\usepackage{booktabs}
\usepackage{xcolor}
\usepackage[colorlinks=true,linkcolor=blue!50!black,citecolor=blue!50!black,urlcolor=blue!50!black]{hyperref}
\graphicspath{{figures/}}

\begin{document}

\title{Fabrication-constrained design of beam-riding nanophotonic lightsails}

\author{Alexander Itin}
\email{alexander.itin@ru.nl}
\homepage{https://ai4science.de}
\affiliation{Radboud University, Nijmegen, The Netherlands}
\affiliation{Independent researcher, Hamburg, Germany}

\date{\today}

\begin{abstract}
Nanophotonic lightsails must reflect the propulsion beam efficiently and stay on it during an acceleration of minutes to days, despite fabrication errors. We search silicon-nitride and silicon gratings for an interstellar mission to $0.05c$--$0.1c$ and a Solar-System mission to 50~km/s under feature-size and thickness constraints motivated by demonstrated fabrication. A screen on the transverse growth accumulated over the flight retains 186 and 455 designs, respectively, in a reference model evaluated at fifteen common-mode fabrication variants. For these designs radiation damping of the least-damped mode is weak, and selected nonlinear flights show that passing the screen does not establish confinement from a finite launch state. The main further sensitivities are the refractive index, the margins of the wavelength band and systematic mismatch between the sail's halves: random errors largely average out under the tested spatial statistics, whereas a coherent mismatch can displace the equilibrium or remove it. Richer cells give limited gains across polarization and beam width. Motivated by the toric-packing construction, we also assess Cairo-network reflectors with polarization-independent response at normal incidence and compare their propulsion performance with archived topology-optimized designs. These results identify the material characterization, fabrication tolerances and launch tests needed to assess candidates for experiment.
\end{abstract}

\maketitle

\section{Introduction}

Laser propulsion could send gram-scale probes to other stars, or small spacecraft across the Solar System within months~\cite{lubin2016,atwater2018,tung2022}. The sail is a thin membrane that must reflect or diffract the beam efficiently, survive its heat, and stay on it for the whole acceleration. Staying on the beam requires restoring forces: a lateral offset or a tilt must change the radiation pressure so that the sail returns. Patterned membranes can provide such forces by diffraction~\cite{ilic2019,srivastava2019,gao2022}, and curved metasurfaces of silicon nanospheres a restoring torque~\cite{gieseler2021}; metasurfaces of homogeneous and core--shell spheres have also been analyzed as broadband reflectors that shorten the acceleration~\cite{whittam2025}. A bigrating beam rider has been shown experimentally to return to the beam's centre and oscillate about it~\cite{chu2019}, grating sails have been fabricated and characterized~\cite{gao2022}, pentagonal photonic-crystal mirrors have been made at centimetre scale~\cite{norder2025}, radiation pressure on lightsail membranes has been measured directly~\cite{michaeli2025}, and tethered photonic-crystal sails have been set in motion by a high-power laser~\cite{norder2026}. These experiments hold the membrane on supports; free-flight beam riding remains to be shown. Multiphysics simulations of flexible metagrating sails show spin-stabilized shapes that keep beam-riding stability under deformation by photon pressure and thermal expansion~\cite{gao2024}; here we treat a rigid strip.

Staying on the beam is not a property of a nominal geometry alone. A restored sail oscillates, and whether its oscillation grows depends on forces that change with the sail's velocity, through the Doppler shift and aberration of the incident light; Refs.~\cite{lin2024,lin2026,lin2026arxiv} derived these forces and optimized gratings for figures of merit of the resulting damping, and Ref.~\cite{lin2025} reviews the photonics of lightsails. The Doppler shift also sweeps the wavelength the sail sees, and a small change of the ridges or of the refractive index can move a narrow interval of mechanical instability into the operating band. Errors common to both halves of the sail preserve its centred equilibrium; differences between the halves create a force and torque bias. These effects require different tests and cannot be inferred from the nominal reflectance. The practical design question is therefore which performance and stability margins remain when the fabricated structure and its optical constants differ from their nominal values.

We search silicon-nitride and silicon gratings with two ridges per period, the cell of the designs of Ref.~\cite{lin2026}, and cells with up to eight, under feature-size and thickness limits motivated by demonstrated fabrication~\cite{gao2022,gao2024,norder2025}, for two missions: acceleration to $0.05c$--$0.1c$, and to 50~km/s. The calculations include the velocity-dependent optical forces of Refs.~\cite{lin2024,lin2026}. For the designs studied here these forces attenuate the least-damped mode little over a flight, which complements the dispersion engineering of Ref.~\cite{lin2026}, which raises the damping of gratings optimized for it. We therefore screen every candidate by the growth accumulated over its flight, on a fine grid of wavelengths, in fifteen combinations of fabrication errors and in the other polarization, and then examine the margins set by material data, the wavelength band, fabrication statistics and the initial state, with nonlinear flights from the public integrator of the authors of Ref.~\cite{lin2026}, used unmodified~\cite{linrepo}. The resulting populations are candidates within a specified reference model, whose sensitivity to those assumptions we quantify.

One-dimensional gratings are designed for one linear polarization. Two-dimensional lattices can reflect independently of it, and their geometry offers more freedom. Our two-dimensional references are motivated by the toric-packing construction of Ref.~\cite{itin2025}: the four-point packing of a square cell has pentagonal Voronoi cells, the Cairo tiling, and a wire network along their walls reflects independently of the polarization at normal incidence. That construction was developed for photonic band-gap design; here it supplies a simple geometric family for finite-thickness reflecting membranes, and we ask how its propulsion performance compares with that of the richer structures obtained by neural topology optimization~\cite{norder2025}.

The companion paper~\cite{ls2} analyzes the dynamical mechanisms behind the screening outcomes, passages through instability, changing mode shapes and nonlinear action exchange, with the methods of the theory of passage through resonances and separatrices~\cite{arnold2006,itin2000captures}. Here the emphasis is on their consequences for design selection. Section~\ref{sec:model} specifies the missions, the gratings and the screen; Sec.~\ref{sec:designs} presents the designs, their performance and the two-dimensional references; Sec.~\ref{sec:margins} assesses the uncertainties that change their classification and the finite-amplitude tests needed for selected candidates; and Sec.~\ref{sec:discussion} draws the implications. The Supplemental Material (SM)~\cite{sm} contains the numerical implementation, convergence tests, design tables and supporting analyses.
\section{Design problem and screening}\label{sec:model}

\begin{figure*}
\includegraphics[width=\textwidth]{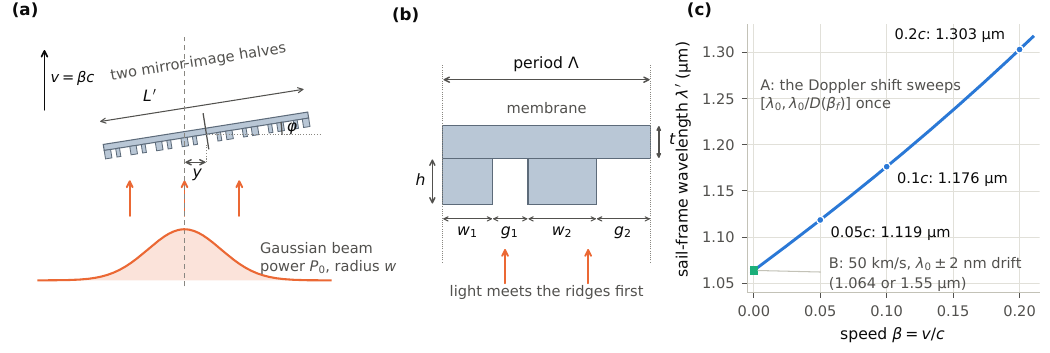}
\caption{(a) The sail: a rigid strip of width $L'$ made of two mirror-image grating halves, with lateral offset $y$ and tilt $\varphi$, in a Gaussian beam of power $P_0$ and radius $w$. (b) The unit cell of one half: two ridges of height $h$ and widths $w_1$, $w_2$, separated by gaps $g_1$, $g_2$, on a membrane of thickness $t$; period $\Lambda$. Light meets the ridges first. (c) What the sail sees. In mission A the Doppler shift sweeps the sail-frame wavelength $\lambda'=\lambda_0/D(\beta)$ once, to 1.119, 1.176 and 1.303~$\mu$m at $0.05c$, $0.1c$ and $0.2c$ ($\lambda_0=1.064~\mu$m); in mission B the speed barely shifts it, but the laser may drift by $\pm2$~nm at 1.064 or 1.55~$\mu$m.}
\label{fig:model}
\end{figure*}

\begin{table}
\caption{The two missions. The sail is a strip of width $L'$ and depth 1~m; powers and masses are per metre of depth. The mass is the payload plus the sail, so it follows the design; flight times are those of the designs of Sec.~\ref{sec:designs}.}
\label{tab:missions}
\footnotesize
\begin{ruledtabular}
\setlength{\tabcolsep}{2.5pt}
\begin{tabular}{lll}
 & A: interstellar & B: Solar System \\
\hline
after & Ref.~\cite{lin2026} & Ref.~\cite{tung2022} \\
target & $0.05c$, $0.1c$ (to $0.2c$) & 50~km/s \\
laser wavelength $\lambda_0$ & 1.064~$\mu$m & 1.064 or 1.55~$\mu$m \\
wavelength seen & swept to $\lambda_0/D(\beta_f)$ & $\lambda_0\pm2$~nm (drift) \\
beam power $P_0$ & 50~GW & 2.6~MW \\
power on the sail & 19.1~GW & 1~MW \\
sail $L'$; beam radius $w$ & 10~m; 20~m & 1~m; 2~m (0.35~m)\footnote{Full beam capture: 99.6\% of the beam on the sail.} \\
payload; total mass & 1~g; 5--17~g & 10~g; 10--12~g \\
flight time & 20~min to 9~h & 1 to 17 days \\
damping scale $P_0/mc^2$ & $5\times10^{-5}$~s$^{-1}$ & $2.5\times10^{-9}$~s$^{-1}$ \\
\end{tabular}
\end{ruledtabular}
\end{table}

\subsection{Two missions}

We consider two missions that bracket laser sailing (Table~\ref{tab:missions}). Mission~A is an interstellar probe, with the beam of Ref.~\cite{lin2026}: a 50~GW laser at 1.064~$\mu$m accelerates a 10~m$^2$ sail carrying a 1~g payload to 5 or 10\% of the speed of light in minutes to hours; we also try 15 and 20\%. Mission~B is a fast Solar-System probe after Ref.~\cite{tung2022}: 1~MW on a 1~m$^2$ sail carrying 10~g accelerates it to 50~km/s over days. The sail model and the gratings are the same for both; what differs is what the sail sees. In mission~A the Doppler shift sweeps the wavelength in the sail's frame once across a band, up to 22\% longer than the laser's at $0.2c$ [Fig.~\ref{fig:model}(c)]. In mission~B the speed shifts it by only 0.18~nm at 1.064~$\mu$m (0.26~nm at 1.55~$\mu$m), but the laser may drift by $\pm2$~nm, and the sail may sit at any wavelength of that window for the whole flight. Its beam is twice as wide as the sail; we also test full capture, with nearly all of the beam on the sail.

Ref.~\cite{lin2026} sets the total mass in mission~A to 1~g. Under our limits the silicon-nitride membrane of a 10~m$^2$ sail alone weighs at least 3.17~g, so we take a 1~g payload plus the sail; the screened sails weigh 5.7 to 17~g in all. The radiation-damping exponent accumulated over a flight, counted in e-folds (factors of $e$), is independent of mass and power to first order in the velocity-dependent forces (Sec.~\ref{sec:damping}), which makes the comparison of damping with design BB of Ref.~\cite{lin2026} fair; the instantaneous rates and frequencies are not, and the growth that a stiffness instability accumulates over the flight scales as $\sqrt{m/P}$ at fixed optical geometry. Design BB is the broadband reflection--transmission grating of that work, optimized over the whole Doppler band of a mission to $0.2c$: two dielectric ridges of permittivities 6.06 and 4.21 on a thin layer of permittivity 2.89, with a period of 1.227~$\mu$m.

\subsection{Sail and forces}

The sail is a rigid strip of width $L'$ in its own frame and mass $m$, made of two halves whose gratings are mirror images [Fig.~\ref{fig:model}(a)]. It moves along the axis of a Gaussian beam of power $P_0$ and radius $w$ with speed $v=\beta c$; transverse to the axis it has a lateral offset $y$ and a tilt $\varphi$. Following Refs.~\cite{lin2024,lin2026}, the force per unit length in the sail frame is
\begin{equation}
\frac{dF'}{ds'}=\frac{D^2I}{c}\left[Q'_1(\delta',\lambda')\,\hat e'_1+Q'_2(\delta',\lambda')\,\hat e'_2\right],
\label{eq:force}
\end{equation}
with $I$ the beam's intensity, $D=\gamma(1-\beta)$ the Doppler factor, $\lambda'=\lambda_0/D$ the sail-frame wavelength, $\hat e'_1$ along the incident wavevector and $\delta'$ the angle of incidence on the sail, which includes the aberration due to the lateral velocity. The radiation-pressure efficiencies $Q'_1$ and $Q'_2$ follow from the reflected and transmitted diffraction orders of the grating, with absorption counted (Eqs.~D1--D2 of Ref.~\cite{lin2026}; equation numbers of that work follow its arXiv version~\cite{lin2026arxiv}). Integrated over the beam profile and the two halves, Eq.~\eqref{eq:force} gives the thrust, the transverse force and the torque. The thrust sets the flight: with $P_{\rm int}$ the power on the sail,
\begin{equation}
\frac{dt}{d\beta}=\frac{mc^2\gamma^3}{P_{\rm int}\,D^2\,Q'_1(0,\lambda')}.
\label{eq:flight}
\end{equation}

The transverse motion $x=(y,\varphi)$, with the force divided by the mass and the torque by the moment of inertia, obeys
\begin{equation}
\ddot x=K(s)\,x+C(s)\,\dot x+N(x,\dot x;s),\qquad s\equiv\lambda',
\label{eq:eom}
\end{equation}
where $K$ and $C$ are the stiffness and velocity blocks of the Jacobian of Ref.~\cite{lin2026} (its Eq.~8) and $N$ collects the nonlinear terms: the efficiencies' dependence on angle beyond linear order, the beam's lateral profile, and the cut-offs of diffraction orders. Every entry of $K$ and $C$ carries the factor $a=2P_0D^2/(mc)$, times beam factors and efficiencies or their first derivatives; in $C$ the sail's velocity enters through the aberration and the Doppler shift, divided by $c$. The four eigenvalues $\xi$ of the linearized system are the growth rates. With $C=0$ and two positive real eigenvalues of $A=-K$, the motion has two oscillatory pairs $\pm i\omega_k$. Because radiation forces are not conservative, $K$ is not symmetric, and two things can go wrong: the two frequencies can coalesce into a complex pair (flutter), or the smaller eigenvalue $k$ of $A=-K$, the soft stiffness, can become negative (divergence)~\cite{bolotin1963,kirillov2013}.

The two halves are mirror images and the beam is centred, so the transverse force and torque are odd in $(x,\dot x)$: the sail is a bigrating in the sense of Refs.~\cite{srivastava2019,chu2019}. The equilibrium $x=0$ therefore persists at every $s$; a zero of the soft stiffness is a pitchfork bifurcation; and the nonlinear terms start at cubic order (SM, Sec.~S1.2). The moment of inertia is that of the strip with the payload spread over it, $mL'^2/12$.

\subsection{Gratings and fabrication limits}

Each half is a one-dimensional grating whose cell has two rectangular ridges on a membrane of the same material, in vacuum [Fig.~\ref{fig:model}(b)]: seven geometric parameters. This is the cell of the designs of Ref.~\cite{lin2026}; cells with three, five and eight ridges are searched in Sec.~\ref{sec:richer}. The materials are silicon nitride (SiN, $n=2.0$) and silicon ($n=3.53$ at 1.064~$\mu$m and 3.48 at 1.55~$\mu$m), with indices constant over each band and small extinction coefficients (SM, Sec.~S1.3)~\cite{gao2024,lin2025}; TE (electric field along the ridges) and TM polarization are designed for separately. Absorption depends strongly on the material: at 1064~nm stoichiometric and silicon-rich SiN differ by more than two orders of magnitude~\cite{kumar2025}. The real index matters more for stability (Sec.~\ref{sec:material}).

The constraints follow fabricated and proposed sails, not general limits: 200~nm SiN with features of 95--100~nm~\cite{gao2022}, 400~nm ridges on 200~nm membranes~\cite{gao2024}, and 200~nm SiN patterned by photolithography with features above 500~nm~\cite{norder2025}. The membrane is at least 100~nm thick, or fixed at 200~nm; the ridges are at most twice as tall as the membrane is thick; the total thickness is at most 600~nm, extended to 1000~nm when we map the speed frontier; and the smallest width and gap are 100~nm (electron-beam tier) or 500~nm (photolithography tier). The period keeps the diffraction orders used for a tilt of at least $2^\circ$. Fabrication errors are sampled by fifteen \emph{fabrication variants} of each design: the nominal geometry; each of three errors alone, at either sign (an edge bias of $\pm5$~nm per edge, a ridge height of $\pm10$~nm, a membrane thickness of $\pm10$~nm); and the eight combinations of their extremes. Each error is applied to both halves alike. These common-mode errors keep the symmetry of the sail; unequal errors on the two halves are treated in Sec.~\ref{sec:unequal}.

\subsection{Searches and solvers}

For each mission, target, material, polarization and fabrication tier, multistart searches (L-BFGS-B from random starts, run to convergence) minimize a smooth measure of the growth over the flight, and the stable families are then polished on the fabrication variants (SM, Sec.~S1.6): 24\,331 searches for mission~A and 40\,260 for mission~B. Each result was evaluated on a fine grid of wavelengths, in the fifteen variants and in the other polarization, and all 11 million evaluations were kept. The efficiencies come from a Fourier modal method (rigorous coupled-wave analysis), with derivatives in angle and wavelength by central differences. The final classification keeps the diffraction orders $-40$ to 40 (70 where $\pm2$ orders propagate) and renders the ridges on 2048 cells per period; the searches used 256 cells, whose rendering error of about $2\times10^{-3}$ in $Q'_1$ turns out to matter (Sec.~\ref{sec:screen}). The nonlinear flights use force tables of their own, whose settings and convergence are given in the SM. An independent solver, FMMAX, agrees to $1.3\times10^{-5}$ in $Q'_1$ on 85 of our designs in all fifteen variants and gives every one the same stability class. On design BB, from the published geometry, our band averages of the damping coefficients and the onset of its growth at $\beta=0.175$ reproduce those of Ref.~\cite{lin2026}, and our driver of the authors' integrator~\cite{linrepo} reproduces their own driver to the last bit (SM, Sec.~S2.2). The campaign cost 1567~core-hours on the Dutch national supercomputer.

\subsection{Radiation damping over a flight}\label{sec:damping}

The only damping in the model is the dependence of the radiation pressure on the sail's velocity, the matrix $C$ of Eq.~\eqref{eq:eom}. Since $C$ carries $a/c=2P_0D^2/(mc^2)$, to first order in $C$ the real part of each eigenvalue is $P_0D^2g_k(\lambda')/(mc^2)$, with $g_k$ a dimensionless function of the design, the wavelength and $w/L'$. Integrated over the flight with Eq.~\eqref{eq:flight}, the mass and the power cancel, and the exponent $D_k=\int\operatorname{Re}\xi_k\,dt$ is the final speed over $c$ times a factor of the design, the form of the result of Ref.~\cite{lin2024}. It is the velocity-dependent contribution to the modal amplitude, which it multiplies by $e^{D_k}$; changes of frequency and mode shape also change the physical motion~\cite{ls2}.

Over the 186 screened designs of mission~A (Sec.~\ref{sec:designs}) the less damped mode accumulates a median of $-0.023$ e-fold over the flight, about 2\% attenuation, and the more damped one $-0.19$; in 23 of them one mode grows net by up to $+0.066$ e-fold, within the screen. In mission~B the less damped mode of the 455 screened designs accumulates a median of $-2.6\times10^{-5}$ e-fold. Dispersion engineering can raise the factor~\cite{lin2026}, but what bounds the motion is the least-damped mode, and the two modes share a fixed total (SM, Sec.~S4.8). Our searches minimized growth under fabrication errors and did not maximize the damping of the least-damped mode. Within these families radiation damping gives little protection against perturbations. A sign-only test, the criterion of the literature and of our searches, can reject negligible accumulated growth: 135 of the 170 best polished designs of mission~A fail it, although at nominal none grows by more than a quarter of an e-fold over the flight. Independently, coarse wavelength or geometry sampling can miss narrow instabilities: evaluated in the fabrication variants on refined grids, 21 of 56 polished designs grow, at up to 3.8~s$^{-1}$. We therefore evaluate a finite-flight growth metric on refined wavelength grids and fabrication variants.

\subsection{The screen and its limits}\label{sec:screen}

\begin{table}
\caption{The labels used for designs. A label holds on the evaluated domain only: the wavelengths of the mission, the fifteen common-mode fabrication variants, one polarization and the stated beam.}
\label{tab:labels}
\footnotesize
\begin{ruledtabular}
\begin{tabular}{p{1.9cm}p{6.2cm}}
label & what it establishes \\
\hline
screened & $G\le0.1$, Eq.~\eqref{eq:G}, in every variant, with angular acceptance $\ge2^\circ$ (ridges on 2048 cells) \\
oscillatory & every mode has a nonzero oscillation frequency, possibly with growth, at every evaluated wavelength and variant; reported separately, not a further gate and not a stability test \\
strict & oscillatory, and no growth rate positive anywhere: the convention of the literature and of our searches, used as a comparator \\
survives & nonlinear flights stay within the modeled range of offset and tilt from the stated initial states; tested on selected designs only \\
\end{tabular}
\end{ruledtabular}
\end{table}

A screen must be cheap enough for every candidate and must not depend on the unknown launch state, so we use the linear growth accumulated where the sail is unstable. It needs only the forces and their first derivatives along the band, 20 to 250~s of one core per design, while a nonlinear flight took 4 to 20~min for one launch state and decides only for that state. For each fabrication variant $\eta$ of mission~A we compute
\begin{equation}
G_\eta=\int_0^{T_\eta}\Bigl[\max_k\operatorname{Re}\xi_{k,\eta}\bigl(\lambda'_\eta(t)\bigr)\Bigr]_+\,dt,\qquad G=\max_{\eta}G_\eta,
\label{eq:G}
\end{equation}
where $[u]_+=\max(u,0)$, $\xi_{k,\eta}$ are the eigenvalues of the linearized transverse dynamics and $T_\eta$ is that variant's own flight; the maximum runs over the nominal geometry and the fourteen variants. The wavelength grid is refined wherever growth or an event is close, until the integral converges (SM, Sec.~S2). In mission~B the laser may sit anywhere in its drift window for the whole flight, so $G_{\rm B}$ is the worst rate in the window, sampled every 0.2~nm, times the flight time at the central wavelength. A design is \emph{screened} when its growth metric does not exceed $G_{\rm th}=0.1$ e-fold in any tested variant and its angular acceptance is at least $2^\circ$ (Table~\ref{tab:labels}). The oscillatory flag, every mode with a nonzero frequency, possibly growing, at every sampled wavelength, is reported separately: it is not a stability test, and a sufficiently short unstable interval can pass the growth screen. Testing fifteen variants establishes the result at those geometries; it does not certify every geometry between them. The reclassification evaluated all candidates of the searches on the fine grid in every variant, with the ridges on 2048 cells, and resolved 106\,040 events in 1.6 million extra solves.

The growth integral is a screening metric, not a bound on physical excursion. Changing mode shapes can amplify offset and tilt even when $G$ is small, and nonlinear restoring forces can confine motion after a large-$G$ passage~\cite{ls2}. Over whole flights the complete linear propagator of the screened designs, with offset, tilt and their rates scaled by 1~m, $1^\circ$ and those amounts times the slowest launch frequency, amplifies the worst initial state by a median of 15 in mission~A (maximum 4780), and offset and tilt alone by a median of 3.5, most at the band's end (SM, Sec.~S4.1). We therefore supplement the screen with this physical-norm propagator, a local launch diagnostic and nonlinear flights of selected designs (Sec.~\ref{sec:flights}).

\emph{Narrow instability intervals.} The instabilities that the fine grid finds are narrow: the events of our mission-A designs are 0.015 to 5.7~nm of sail-frame wavelength wide, almost all divergences, and those at the band's end are 8 to 80 times narrower than any feature of the efficiencies near them. What varies on their scale is the soft stiffness, which sits near zero; a change of order $10^{-3}$ in the efficiencies, the error of rendering the ridges on 256 cells, is enough to bring it there, which is why these events appear only when the ridges are rendered finely [Fig.~\ref{fig:flights}(a)]. The cheaper bound of the peak rate times the flight overestimates their growth by up to three orders of magnitude (SM, Sec.~S2.13). Most lie at the band's end, where an optimizer working against a hard window leaves its solutions, so the failure that the optimization leaves is a soft mode: a target for the objective rather than for a tighter margin on the rate.
\section{Designs for the two missions}\label{sec:designs}

\begin{table}
\caption{From the searches to the designs. Candidates: designs that oscillate at nominal and in all fifteen variants on the coarse grid. The lower rows describe the designs screened at $G\le0.1$ (Table~\ref{tab:labels}).}
\label{tab:results}
\footnotesize
\begin{ruledtabular}
\setlength{\tabcolsep}{2.5pt}
\begin{tabular}{lll}
 & A: interstellar & B: Solar System \\
\hline
searches & 24\,331 & 40\,260 \\
candidates & 1074 & 10\,611 \\
oscillatory, all variants & 250 & 1330 \\
screened, $G\le0.1$ & 186 & 455 \\
screened, $G\le0.01$ & 77 & 447 \\
strict & 43 & 49 \\
\hline
target & 164 at $0.05c$, 22 at $0.1c$ & 50~km/s \\
SiN TE; SiN TM; Si & 128; 49; 9 & 66; 346; 43 \\
angular acceptance & $2^\circ$ to $27^\circ$ & at least $2^\circ$ \\
flight time & 20~min to 9~h & 1 to 17 days \\
absorbed power & 0.1--3.3~MW & 0.01--172~W \\
\end{tabular}
\end{ruledtabular}
\end{table}

Table~\ref{tab:results} follows the designs from the searches to the screen. In mission~A about one search in twenty ends in a candidate, in mission~B one in four; the screen then keeps those that grow by at most a tenth of an e-fold in every fabrication variant.

\begin{figure*}
\includegraphics[width=\textwidth]{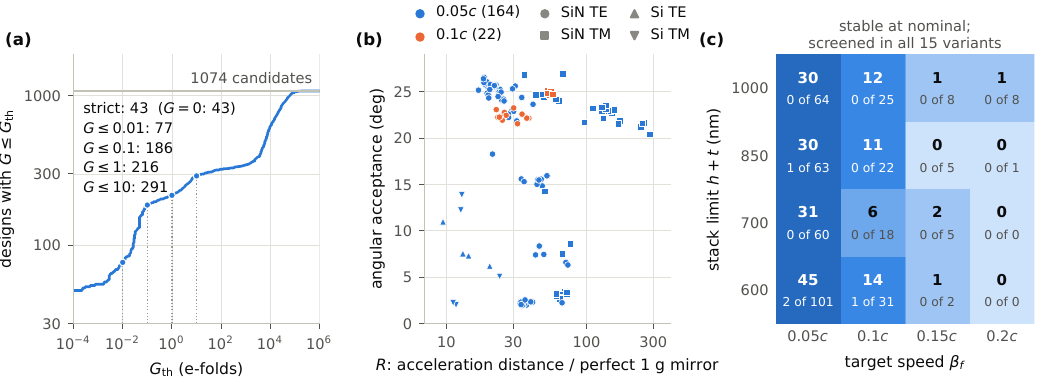}
\caption{Mission A. (a) Designs with $G\le G_{\rm th}$ among the 1074 candidates, in the fifteen variants on the fine grid. (b) The 186 designs at $G\le0.1$: angular acceptance against $R$, the acceleration distance over that of a perfect mirror of 1~g in the same beam, by target speed (colour) and by material and polarization (marker). (c) The speed frontier without the polish (100~nm tier, free membrane): designs stable at nominal on the fine grid (bold) against the limit on the total thickness and the target speed, and how many of those evaluated in all variants are screened at $G\le0.1$.}
\label{fig:relativistic}
\end{figure*}

\subsection{Mission A: to a tenth of the speed of light}

Of the 1074 candidates, 186 pass the linear flight screen at $G\le0.1$, four times as many as pass the strict test [Fig.~\ref{fig:relativistic}(a)]. They are nearly free of events: the 77 that grow by at most a hundredth of an e-fold cross no unstable interval at all, and the 186 together cross three. Most are SiN in TE; 164 reach $0.05c$ and 22 reach $0.1c$, with angular acceptance up to $27^\circ$, and they need 10 to 300 times the acceleration distance of a perfect 1~g mirror in the same beam [Fig.~\ref{fig:relativistic}(b)]. They absorb up to $1.7\times10^{-4}$ of the beam on the sail, 0.1 to 3.3~MW (Table~\ref{tab:results}). Their temperatures are discussed in Sec.~\ref{sec:material}.

No acceptable candidate was found at higher speeds within the explored two-ridge family and search budget. No search reaches $0.2c$ within 600~nm of total thickness, nor do any of three million random geometries. Thicker stacks extend the frontier at nominal, to $0.2c$ with 1000~nm, but no design above $0.1c$ passes the screen in all fabrication variants [Fig.~\ref{fig:relativistic}(c)]. A large search is strong evidence about this family, not an impossibility proof.

\begin{figure*}
\includegraphics[width=\textwidth]{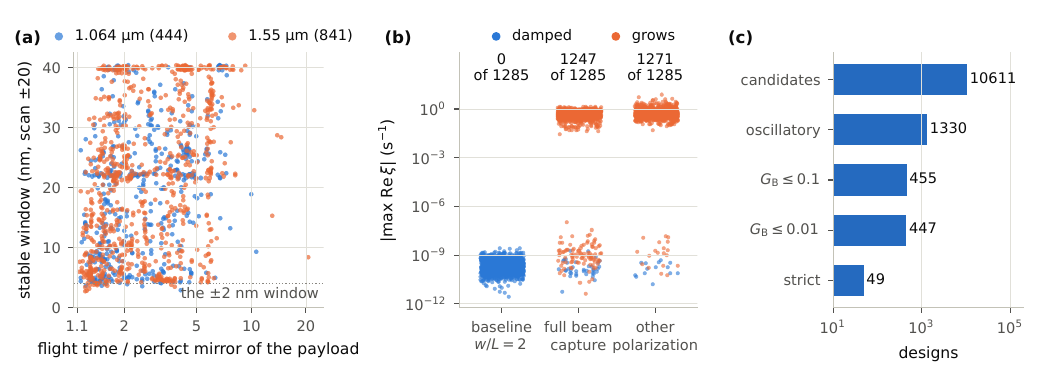}
\caption{Mission B. (a) The stable window of laser wavelengths, from a scan of $\pm20$~nm, against the flight time over that of a perfect mirror of the payload, for the 1285 best designs of the searches, by laser wavelength. (b) The largest $|\operatorname{Re}\xi|$ with the baseline beam ($w/L'=2$), at full capture ($w/L'=0.35$) and in the other polarization, damped (blue) or growing (orange). (c) Candidates, oscillatory in all variants, screened at $G_{\rm B}\le0.1$ and $\le0.01$, and strict.}
\label{fig:nonrelativistic}
\end{figure*}

\subsection{Mission B: to 50~km/s}\label{sec:missionB}

Without a Doppler sweep the sail sits near one wavelength for days, and oscillatory designs are plentiful: 1330 candidates are oscillatory in every variant, and 455 pass the screen, most of them SiN in TM [Fig.~\ref{fig:nonrelativistic}(c)]. The fastest fly within 1.1 times the time of a perfect mirror carrying the payload alone, and many stay stable over far more than the $\pm2$~nm drift: for about one in ten of the best designs the whole $\pm20$~nm scan is stable [Fig.~\ref{fig:nonrelativistic}(a)].

Two changes undo them [Fig.~\ref{fig:nonrelativistic}(b)]. With nearly the whole beam on the sail, 1247 of the 1285 best designs grow, at up to 1.4~s$^{-1}$; in the other polarization 1271 grow, most of them because a mode stops oscillating. In the families we searched, the screened one-dimensional sails are therefore tied to a beam wider than themselves and to one linear polarization, and radiation damping, at most $3.4\times10^{-4}$ e-fold over the flight, cannot help; an objective that asks for both conditions did not remove the tie under fabrication errors (Sec.~\ref{sec:richer}). The time-dependent response to a drifting wavelength is analyzed in Ref.~\cite{ls2}.

\subsection{Richer cells and both polarizations}\label{sec:richer}

A second campaign searched cells of three, five and eight ridges, each with its own width and gap, under the same fabrication limits, with two new objectives that asked for both conditions at once: the worse of the two polarizations, and in mission~B the worse of the wide beam and full capture. More ridges made stable designs rarer, not better, and no search with more ridges ended stable at $0.2c$. The joint objectives found designs stable in both conditions at the nominal geometry, already with two ridges, but in the fifteen variants only one of the 488 such hits remains screened in both polarizations, a three-ridge SiN grating of mission~B at 1.55~$\mu$m, and none at both beam widths: the fabrication errors remove what the nominal designs gain (SM, Sec.~S3.5).

\subsection{Cairo networks as two-dimensional optical references}\label{sec:networks}

\begin{figure*}
\includegraphics[width=\textwidth]{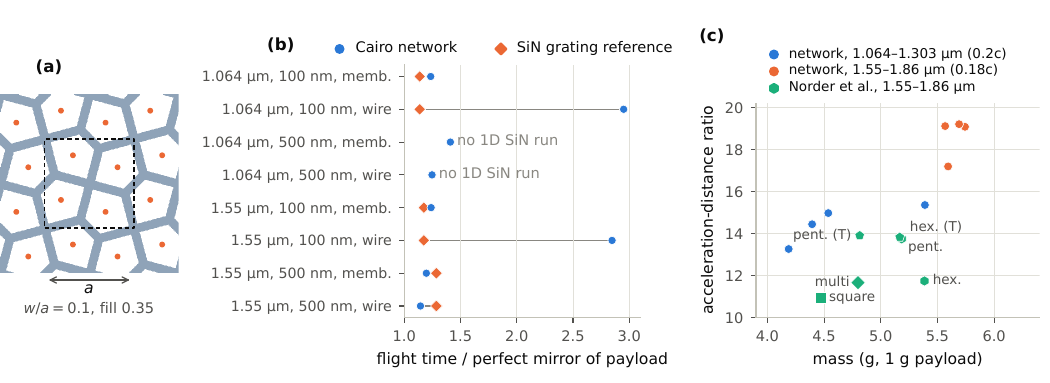}
\caption{Two-dimensional optical references. (a) Cairo wire network obtained from the Voronoi walls of the four-point toric packing~\cite{itin2025}, shown at $w/a=0.1$ (area fraction 0.35); the dashed square is the unit cell, and the dots mark the generating points. (b) Mission-B flight-time ratios for the best SiN network in each case and SiN grating references at the same wavelength and feature-size tier, both evaluated with the common $\lambda_0\pm2$~nm window metric; the denominator is the flight time of a perfect mirror with the payload mass. The grating references are selected by optical performance from the comparison cohort specified in the SM. (c) Acceleration-distance ratio against total mass. The orange networks and the six archived designs of Ref.~\cite{norder2025} share the 1.55--1.86~$\mu$m band, ending at $0.180c$; the blue networks use 1.064--1.303~$\mu$m, ending at $0.2c$. The denominator is the corresponding distance of a perfect mirror with the payload mass. The archived designs use the field along their first lattice vector; T denotes time optimization, the others distance optimization.}
\label{fig:networks}
\end{figure*}

Our two-dimensional study is motivated by the toric-packing construction of Ref.~\cite{itin2025}. The Voronoi walls of its four-point packing form a Cairo network of pentagons [Fig.~\ref{fig:networks}(a)]. We use these walls as a SiN reflector with four geometric parameters: cell size, wire width, wire height and the thickness of a supporting membrane, zero for a free-standing network. Its p4g symmetry makes the specular response at normal incidence independent of the angle of a linear polarization. This gives a simple family in which to assess the trade-off between restricted geometry, fabrication limits and propulsion performance; optimal packing does not by itself make an optimal lightsail.

We optimized networks under the limits of Sec.~\ref{sec:model}, at both feature-size tiers, with and without a supporting membrane (SM, Sec.~S7). For mission~B the best flight-time ratios are 1.14 at 1.55~$\mu$m and 1.24 at 1.064~$\mu$m. Figure~\ref{fig:networks}(b) compares them with SiN gratings under the same wavelength-window metric: the gratings do better with the 100~nm feature limit, the networks with 500~nm features at 1.55~$\mu$m, where photolithography leaves a one-dimensional grating little freedom. The gratings are nominal optical references, and the network cases do not pass the subsequent growth check. The network's response does not change when the linear polarization rotates at normal incidence, whereas a grating screened in one polarization generally loses its stability in the other (Sec.~\ref{sec:missionB}).

We also evaluated the six archived geometries of Norder \emph{et al.}~\cite{norder2025,norder2025data}, including their pentagonal and hexagonal designs; their pentagonal mirror was fabricated by optical lithography as a suspended 200~nm SiN membrane of $6\times6$~cm$^2$ with about $1.5\times10^9$ holes. Over the common 1.55--1.86~$\mu$m band, corresponding to acceleration to $0.180c$, their acceleration-distance ratios are 10.9 to 13.9, compared with 17.2 to 19.2 for the Cairo networks [Fig.~\ref{fig:networks}(c)], with common material and mission assumptions. The published free-form geometries therefore have the lower acceleration distances in this benchmark; the Cairo family offers a simpler parameterization and polarization independence at normal incidence protected by symmetry.

Separately, we re-evaluated the archived designs for the full $0.2c$ mission with the inputs of Ref.~\cite{norder2025}. A larger plane-wave expansion and full-interval integration give 23.9~min for the distance-optimized hexagonal geometry, compared with 28.3~min recovered from its archived spectrum; the corresponding pentagonal geometry gives 24.1~min in the published polarization. Their difference is comparable to the changes under the last increase of the truncation, so the two times are similar at the tested resolution, while their acceleration distances and polarization responses remain different. The reproduction checks, the comparison at unchanged quadrature and the remaining dependence on the resolution are documented in the SM, Sec.~S7.6.

Beam riding adds a further requirement. In the adopted rigid-sail model, each archived design has a non-oscillatory mode at some sampled wavelength for every tested plane--polarization combination, and all 64 reported network cases grow. For the Cairo network, a twofold rotation about the normal forces the normal-incidence lateral force to vanish. In the mirrored-half construction used here, each half must therefore break that symmetry to supply the required lateral diffraction force, which motivates lower-symmetry extensions of the Cairo family, with their polarization response assessed again once the symmetry is changed.
\section{Margins beyond the reference model}\label{sec:margins}

The populations of Sec.~\ref{sec:designs} are defined by the reference optical data, the mission bands and the sampled common-mode errors. We now vary these assumptions to identify the margins that govern their practical use. The largest changes arise from the refractive index, the limits of the wavelength band and systematic differences between the two halves. These checks are applied separately and have different coverage; their intersection identifies candidates for further assessment rather than establishing survival under all uncertainties acting together.

\subsection{Material data, temperature and payload}\label{sec:material}

The real index matters more for stability than the absorption. With the dispersive index of Ref.~\cite{luke2015} for SiN ($n=2.011$ at 1.064~$\mu$m against our 2.0), 91 of the 177 screened SiN designs of mission~A keep their label, and 362 of 412 in mission~B; for Si, with the index of Ref.~\cite{green2008}, which raises the real index at 1.064~$\mu$m from 3.53 to 3.5518, 2 of the 9 of mission~A and 4 of the 6 of mission~B at 1.064~$\mu$m keep it, while changing the absorption alone changes none of these classifications (SM, Sec.~S4). The screen is therefore conditional on the index, whose uncertainty belongs among the errors a robust design must tolerate. Radiating from both faces with unit emissivity at the largest absorption along the band, the SiN designs of mission~A would reach 690 to 1010~K and the Si designs 1080 to 1400~K, more with the larger extinction coefficient of Ref.~\cite{green2008}; the thermo-optic shift of SiN at these temperatures, $+0.012$ in the index, is as large as the index changes that move the labels, so the designs need temperature-dependent optical constants and a thermal design~\cite{holdman2022,jaffe2023}. The flights do not couple this thermal feedback; geometric fabricability is not yet operation at the proposed intensity. In mission~B the SiN designs stay below 300~K. A compact payload at the centre, which lowers the moment of inertia, changes few labels (SM, Sec.~S4.4).

\subsection{Margins of the band}\label{sec:band}

Mission~A's screen holds on its nominal band: moving the launch wavelength by $\pm2$~nm, or raising the final speed by 2 or 5\%, keeps only 56 of the 186 screened designs under all four changes; for a shifted launch the retained verdicts rest on an approximation checked by full calculations (SM, Sec.~S4.10). In mission~B, widening the window by the Doppler shift keeps 444 of the 455; the others grow only at the widened edges, where the optimizer left them (SM, Sec.~S4.3). Of the reference-model populations, 66 interstellar and 385 Solar-System designs satisfy all the separately applied sensitivity filters of the SM, and 29 interstellar designs also the four band-margin tests, whose shifted-launch verdicts are approximate (SM, Sec.~S4). These are preliminary screening counts with the coverage stated there; in particular, the scalar unequal-halves filter among them does not establish a usable asymmetric equilibrium for every design (Sec.~\ref{sec:unequal}).

\subsection{Random errors and systematic mismatch}\label{sec:unequal}

Applying the same fabrication error to both halves, as our variants and the sensitivity analysis of Ref.~\cite{lin2026} do, preserves the cancellation of lateral force and torque at the centred state. Independent errors need not preserve it, and their effect depends on their spatial statistics.

\emph{Random errors.} We model spatial disorder as zero-mean errors that vary from period to period. For 13 screened designs of both missions we drew independent errors of every edge, of the ridge height and of the membrane thickness ($\sigma_{\rm edge}=1$ to 5~nm, $\sigma_h=\sigma_t=2$ to 10~nm), correlated over one period, ten periods or 1~mm, independently on the two halves. Over the $\sim10^6$ periods of a half they average down, and the bias they produce, whose variance a linearized model gives exactly and a Monte Carlo of $10^4$ sails confirms within 2\%, is two to three orders of magnitude below that of a uniform difference between the halves. In none of $10^6$ draws of any of the 27 scenarios was a usable equilibrium of the full $(y,\varphi)$ balance lost; flights of the 99th-percentile realization reach $0.05c$ for the three mission-A designs flown, and for the most fragile design, of mission~B, the probability of leaving the modeled range near the end of its flight is below 1\% in every scenario (SM, Sec.~S5.1).

\emph{Systematic differences.} A difference of the mean parameters between the two halves, repeated over every period, does not average down: it adds a force and torque bias, which can displace the equilibrium or remove it. We continued the asymmetric equilibrium of the complete $(y,\varphi)$ balance as the difference grows, for four designs of one SiN TE family at launch, under opposite errors on the two halves of $\pm5$~nm per edge (a 20~nm difference in ridge width) or $\pm10$~nm in membrane thickness (Table~\ref{tab:continuation}). One design loses its equilibrium at 4.31~nm per edge, below the nominal 5~nm; another keeps a statically stable equilibrium to 20~nm per edge, but 5~m off the axis at 5~nm. The bias tilts the sail through the stiff mode, and the tilt softens the soft mode: in the first design the soft stiffness falls from 99 to 64~s$^{-2}$ at $1^\circ$ and through zero before $1.7^\circ$, where the branch folds. Every statically stable equilibrium found at launch has $|\operatorname{Re}\xi|\le10^{-5}$~s$^{-1}$, so failure at launch is the disappearance of a branch, not a local instability. Existence of an equilibrium, its displacement and capture from the launch state are separate questions: launched with the state of Ref.~\cite{lin2026} about the axis, three of the four designs leave the modeled range within 0.3~s at their largest nominal error, while launched about their displaced equilibria the two that have one reach $0.05c$.

A cheaper diagnostic projects the bias onto the soft mode $q$. Where that mode softens, $\ddot q=f-kq+|c|q^3$ with $k>0$, the well disappears when the stable equilibrium merges with a barrier, at
\begin{equation}
|f_{\rm crit}|=\frac{2k^{3/2}}{3\sqrt{3|c|}} ,
\label{eq:fcrit}
\end{equation}
which vanishes as $k^{3/2}$, so nearly soft designs are the most fragile; in this scalar cubic model a hardening mode always keeps a displaced equilibrium. Under at least one of the tested opposite edge, ridge-height or membrane-thickness errors, the projected bias exceeds $f_{\rm crit}$ in 54 of the 186 screened designs of mission~A (SM, Sec.~S5.2). The continuations show that this frozen one-mode diagnostic can err in either direction, because the bias also excites the tilt and changes the soft stiffness: one design loses its branch while its nominal projected bias is only 0.066 of $f_{\rm crit}$; another retains a branch to 20~nm per edge, although the scalar estimate predicts loss near 5.7~nm. Passive adjustment to asymmetric loading has been proposed before~\cite{srinivasan2016}; damping, as from internal degrees of freedom~\cite{rafat2022}, can reduce motion about a displaced equilibrium but cannot restore a branch that has disappeared.

\begin{table*}
\caption{Equilibria of the complete $(y,\varphi)$ balance under opposite errors on the two halves, for four SiN TE designs of mission~A at launch: soft stiffness $k$ of the symmetric sail, projected bias over $f_{\rm crit}$ at the nominal error (5~nm per edge, 10~nm in $t$), error per edge or in $t$ at which the equilibrium is lost, the equilibrium at the nominal error, and flights with the initial state of Ref.~\cite{lin2026} placed about the axis or about the displaced equilibrium.}
\label{tab:continuation}
\begin{ruledtabular}
\begin{tabular}{lcccccc}
design, soft mode & $k$ (s$^{-2}$) & error & $|f|/f_{\rm crit}$ & lost at & equilibrium & about axis; about equilibrium \\
\hline
1, hardening & 435 & edge & -- & $>20$~nm & 3.4~m, $-0.31^\circ$ & leaves at 0.04~s; reaches $0.05c$\footnotemark[1] \\
2, softening & 99 & edge & 0.066 & 4.31~nm & none & leaves at 0.08~s; -- \\
2, softening & 99 & $t$ & 0.11 & $>40$~nm & $-0.27$~m, $0.46^\circ$ & reaches $0.05c$; reaches $0.05c$ \\
3, softening & 162 & edge & 0.88 & $>20$~nm & 5.0~m, $0.16^\circ$ & leaves at 0.27~s; reaches $0.05c$ \\
4, softening & 46 & $t$ & 2.6 & 5.36~nm & none & leaves at 0.28~s; -- \\
\end{tabular}
\end{ruledtabular}
\footnotetext[1]{The displaced equilibrium grows near the end of the band ($G=1445$); the flight passes through it.}
\end{table*}

Continuation tests whether a usable equilibrium exists; trajectories from the specified launch states test whether the sail remains near it. Launching about a surviving displaced equilibrium can restore a bounded trajectory even when launching about the axis does not, which makes systematic matching and launch calibration practical design variables. Tolerance to random disorder does not establish tolerance to a coherent mismatch, and Eq.~\eqref{eq:fcrit}, cheap to compute, serves only as a first filter.

\subsection{Finite-amplitude launch tests}\label{sec:flights}

\begin{figure}
\includegraphics[width=\columnwidth]{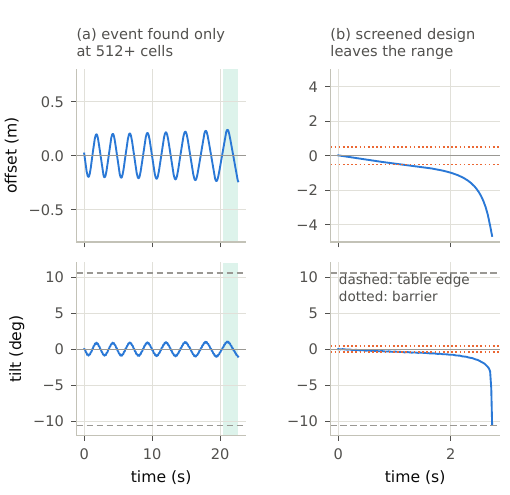}
\caption{Two nonlinear flights of mission-A designs, offset and tilt against time, from the initial state of Ref.~\cite{lin2026}. Dashed: the edge of the force table ($10.6^\circ$); dotted: the soft mode's barrier amplitude; shaded: the event. (a) A band-end divergence that has no growth with the ridges rendered on 256 cells and grows at $0.65$ to $0.72$~s$^{-1}$ from 512 cells on; the flight, started at $\beta=0.0495$, 0.5~nm of sail-frame wavelength before the event, crosses it and reaches $0.05c$. (b) A screened design ($G\le0.1$) whose barrier lies below the energy of the initial state: it crosses the barrier's amplitude within about a second and leaves the modeled attitude range after 2.7~s. Leaving the range marks the limit of the computed forces, which are not extrapolated beyond it.}
\label{fig:flights}
\end{figure}

The screen is linear and refers to no initial state, so we test selected designs in nonlinear flights from the initial state of the flights of Ref.~\cite{lin2026} ($y_0=0.001w$, $\varphi_0=0.01^\circ$, $v_{y0}=-0.5$~m/s, $\dot\varphi_0=-0.005$~rev/s) and from a state 100 times smaller. A flight outcome refers to its initial state and to the range of the force tables: leaving that range is not yet a computed escape from the beam, but no restoring force is computed beyond it. Figure~\ref{fig:flights} shows two flights that bear on selection: numerical resolution changes the detected linear stability [panel (a)], and passing the screen does not ensure confinement at finite amplitude [panel (b)]. Conversely, nonlinear hardening confines trajectories that the screen rejects: four TM designs launched inside a divergence, with linear exponents of 29 to 609, and the one interior event of our designs ($G=123$ on the fine grid) are crossed in bounded flights that reach $0.05c$ (SM, Sec.~S6.3; the mechanism is analyzed in Ref.~\cite{ls2}).

To identify vulnerable launches we project the initial state onto each design's soft mode, $\ddot q=-k(s)q-cq^3$ with the cubic coefficient $c$ computed from the forces at finite offsets and tilts, and compare its energy with the local barrier $E_b=k^2/(4|c|)$ where the mode softens ($k>0$, $c<0$). As a diagnostic it decides 13 of 14 outcomes of seven designs flown from both states, and it catches what $G$ cannot: two fabrication variants with no event leave the modeled range from the larger state within 1.5~s, because that state carries 4.7 and 10 times their barrier. With the larger initial state projected onto each design's own soft mode, six of the 186 screened designs of mission~A have a launch barrier below its energy in at least one tested variant, and 180 pass this diagnostic (SM, Sec.~S6.1). Of two screened designs flown whose launch barrier lies below the energy of the larger state, one leaves the modeled range [Fig.~\ref{fig:flights}(b)]; the other survives despite exceeding its barrier at launch, because its stiffness rises fivefold within the first quarter period. The barrier is a frozen, one-mode estimate, so it is used to prioritize nonlinear tests, not to certify acceptance.
\section{Discussion}\label{sec:discussion}

The searches identify grating designs that meet a specified growth screen under geometric fabrication constraints, together with the sensitivities that limit that classification. For the interstellar mission, screened candidates were found to $0.1c$ within the explored families and budget, with up to eight ridges per period none above it, and the broader Doppler bands remain restrictive. In the Solar-System mission the tested wavelength windows allow more candidates, but beam width and polarization remain operating constraints: the screened one-dimensional designs are tied to a beam wider than the sail and to one linear polarization, and the median screened design of mission~A flutters below $w/L'=1.5$. Additional ridges give limited gains under the fabrication variants, including one three-ridge design screened in both polarizations. These findings define the scope of the explored search rather than a universal limit on grating sails.

Since passive damping is small, an oscillation excited at launch or at a passage persists through the flight; active damping through a modulated beam, as demonstrated for a bigrating~\cite{chu2019}, faces a growing light-travel delay~\cite{mackintosh2024,lin2024}, so the oscillation has to be kept small from the start.

The next design objective should combine acceleration performance with material uncertainty, wavelength margins, half-to-half mismatch and a specified launch ensemble. Experimental assessment can follow the same order: characterize the optical constants and the geometry, measure force and torque over the intended wavelength and angle range, and test finite perturbations about the relevant equilibrium. For two-dimensional patterns, the specific next step is to give each half of a Cairo network the lower symmetry that a lateral force needs, and to reassess its polarization response. Architectures beyond flat membranes~\cite{campbell2026} add more, and neural surrogates trained on the stored evaluations~\cite{nikulin2022,schurov2024} could make such searches cheaper.

The model holds the beam's radius fixed over the flight, as Refs.~\cite{lin2024,lin2026} do. Our designs need 9.5 to 284 times the acceleration distance of a perfect 1~g mirror, about $10^{10}$ to $3\times10^{11}$~m in mission~A, against a Rayleigh range of $1.2\times10^{9}$~m for $w=20$~m; holding that radius at a distance $L$ needs a transmitter of radius $\lambda_0L/(\pi w)$, about 0.2 to 5~km, and 0.4 to 9~km in mission~B. The acceleration distance, and with it the aperture, is a cost the screen does not see. The rigid model omits the membrane's flexural modes, the further rigid degrees of freedom of a three-dimensional sail, coupled thermal evolution and pointing jitter, so these results guide candidate selection and the measurements needed to assess it; the companion study~\cite{ls2} provides the dynamical explanation of the passages encountered along that path.

\begin{acknowledgments}
The author thanks R.~Norte for inspirational discussions about laser sails. This work used the Dutch national e-infrastructure with the support of the SURF Cooperative using grant no.~\mbox{EINF-19390}. Access to the supercomputer Snellius was provided under the NWO call ``Computation time national computer systems 2026''.
The author used large language model assistants (Claude Opus 5.5 and Claude Fable 5.2, Anthropic; Astra 6, OpenAI) for programming, running and analysing numerical calculations, reviewing drafts, and drafting and editing the text. The research questions, the approach and the interpretation of the results are the author's own; the author has checked the derivations, code and reported numbers.
\end{acknowledgments}

\emph{Data availability.} The data that support the findings of this article, the code and the mapping of every number to its source are available from the author upon reasonable request.

\bibliography{refs_etal}
\end{document}